\documentclass[11pt]{article}

\usepackage{jheppub} 
\usepackage[normalem]{ulem}
\usepackage[T1]{fontenc}
\usepackage{slashed,amsmath,amsfonts,amssymb,bbm}
\usepackage{mathrsfs,wasysym}
\usepackage{units}
\usepackage{graphicx}
\usepackage{makecell}
\usepackage{booktabs,multirow}
\usepackage{commath}
\usepackage{xspace}
\usepackage[dvipsnames]{xcolor} 
\usepackage{comment}
\usepackage{float}
\usepackage{hyperref}
\usepackage{caption}
\usepackage[capitalise]{cleveref}
\usepackage{placeins}
\newcommand{\DM}{{\rm DM}}

\subheader{\rm IFT-UAM/CSIC-26-167}

\title{
Boosted Dark Matter Across the Cosmic Ray Energy Spectrum
}
\author[a,b]{David~Alonso-González,}
\author[b]{David~Cerde\~no,}
\author[c]{Alejandro~Ibarra,}
\author[c]{Alessia~Musumeci}
\affiliation[a]{Departamento de F\'isica Te\'orica, Universidad Aut\'onoma de Madrid, Cantoblanco,\\ E-28049, Madrid, Spain}
\affiliation[b]{Instituto de F\'isica Te\'orica IFT-UAM/CSIC, 
Cantoblanco, E-28049, Madrid, Spain}
\affiliation[c]{Technical University of Munich, TUM School of Natural Sciences, Physics Department, 85748 Garching, Germany}
\emailAdd{david.alonsogonzalez@uam.es}
\emailAdd{davidg.cerdeno@gmail.com}
\emailAdd{ibarra@tum.de}
\emailAdd{alessia.musumeci@tum.de}

\abstract
{Cosmic rays can transfer part of their energy to dark matter (DM) particles, producing a boosted component that can be detected in experiments otherwise insensitive to light DM. In this work, we investigate the production of boosted DM across the cosmic ray energy spectrum, from Galactic cosmic rays at lower energies to ultra-high-energy cosmic rays (UHECRs) of extragalactic origin. In our calculation, we account for the loss of coherence in DM-nucleus scattering, both in the production of boosted DM and in its propagation through the Earth. We derive constraints on the spin-independent DM-proton scattering cross section from XENONnT and MiniBooNE, as well as projected sensitivities for XLZD and DUNE. We find that the sensitivity of the experiments considered is largely determined by the Galactic contribution, although the extragalactic contribution can be non-negligible in some instances. 
}

\begin{document}

\notoc

\maketitle

\newpage

%%%%%%%%%%%%%%%%%%%%%%%%%%%%%%%%%%%%%%%%%%%%%%%
\section{Introduction}
\label{sec:intro}
%%%%%%%%%%%%%%%%%%%%%%%%%%%%%%%%%%%%%%%%%%%%%%%

The existence of dark matter (DM) in our Universe is firmly established from observations of its gravitational effects on galactic, cluster and cosmological scales. If DM consists of elementary particles, they are also expected to populate the Solar neighbourhood, raising the hope for their direct detection in terrestrial underground experiments. In the Standard Halo Model (SHM), their velocity distribution in the Galactic frame is a Maxwellian truncated at the local escape speed~\cite{Drukier:1986tm}. The small kinetic energies of DM particles in the Galactic halo severely limit the sensitivity of conventional nuclear-recoil experiments to sub-GeV DM, as the resulting recoil energies typically fall below the detection thresholds.

DM particles can also interact with energetic cosmic rays in our Galaxy~\cite{Bringmann:2018cvk,Ema:2018bih}. In these collisions, cosmic rays can transfer part of their energy to DM particles, generating a flux of boosted DM with velocities potentially much larger than those characteristic of the Galactic halo. This mechanism opens a complementary avenue for DM searches, particularly for light DM particles which can now produce nuclear recoils above the experimental detection threshold. The phenomenology of cosmic ray-boosted DM has been investigated in several works (see, e.g., Refs.~\cite{Cappiello:2019qsw,Ge:2020yuf,Xia:2021vbz,Alvey:2022pad,Ghosh:2024dqw,Bell:2026bhb}), as well as in experimental searches \cite{LZ:2025iaw,PandaX-II:2021kai}. 

In this work we compute the boosted DM flux across the whole cosmic ray spectrum, from Galactic cosmic rays to ultra-high-energy cosmic rays (UHECRs)~\cite{Globus:2025ftu,AlvesBatista:2019tlv,Kotera:2011cp} of extragalactic origin. The resulting boosted DM particles may propagate over cosmological distances and contribute to the flux reaching Earth. Whereas the cosmological DM distribution is well known from observations, with $\rho_{\DM,0} \simeq 1.26 \times 10^{-6}\,{\rm GeV \,cm^{-3}}$~\cite{Planck:2018vyg}, the UHECR flux depends not only on the cosmic ray spectrum observed today, but also on the evolution of their sources with redshift and on the energy losses associated with cosmological expansion. To this end, we will consider different well-motivated choices for the composition and possible sources of UHECRs.

In our calculation, we consistently take into account the loss of coherence in DM-nucleus scattering at large momentum transfers, including both coherent and incoherent contributions to the scattering cross section~\cite{Bednyakov:2018mjd,Bednyakov:2021bty}. This effect is relevant not only for the production of boosted DM by energetic cosmic rays, but also for the attenuation of the boosted DM flux during its propagation through the Earth. Further, we investigate the relative importance of the different cosmic ray populations for boosted DM searches in direct detection and neutrino experiments. Concretely, we derive constraints on the  spin-independent DM-proton scattering cross section from XENONnT and MiniBooNE, as well as projected sensitivities for future experiments such as XLZD and DUNE. 

The paper is organized as follows. In \cref{sec:UHeCRsBDM} we describe the cosmic-ray spectrum across the whole energy scale. In \cref{sec:gal,sec:EG}, we compute the flux of DM boosted by galactic cosmic rays and extragalactic ones, respectively. In \cref{sec:DD} we derive constraints and projections from direct detection and neutrino experiments, and we conclude in \cref{sec:conclusions}. Details on the recast of experimental limits are given in Appendix~\ref{sec:derivationoflimits}.

\section{Cosmic rays across the energy spectrum}
\label{sec:UHeCRsBDM}

Cosmic rays (CRs) are a non-thermal population of particles whose properties are encoded in their energy spectrum, mass composition and arrival directions. Charged CRs span energies from tens of MeV up to a few $10^{11}$~GeV, with a steeply falling spectrum that is well described by a broken power law, $dN/dE \propto E^{-\gamma}$. The spectral index steepens from $\gamma \simeq 2.7$ to $\gamma \simeq 3$ at the \textit{knee}, at a few PeV, and further to $\gamma \simeq 3.3$ at the \textit{second knee}, at $\sim 100$~PeV, before hardening again to $\gamma \simeq 2.5$ at the \textit{ankle}, at a few EeV. 

The breaks in the cosmic ray energy spectrum suggest that the cosmic ray flux is  the sum of three populations \cite{Hillas:2005cs,Gaisser:2013bla}. Population 1 (Pop.~1) is believed to originate predominantly from Galactic astrophysical sources, such as supernova remnants, where particles are accelerated through diffusive shock acceleration. Once released into the interstellar medium, cosmic rays propagate through the Galaxy, undergoing diffusion due to scattering with turbulent magnetic fields, as well as energy losses, reacceleration and interactions with interstellar gas. An important feature of Galactic cosmic rays is that their flux depends on position, reflecting the spatial distribution of their sources and the propagation conditions throughout the Galaxy. In particular, the cosmic ray density and energy spectrum depend on the distance from the Galactic center and the height above the Galactic plane. 

Population 2 (Pop.~2) is assumed to be an additional Galactic component of uncertain astrophysical origin, introduced to account for the cosmic-ray flux between the knee and the onset of extragalactic dominance \cite{Hillas:2005cs,Thoudam:2016syr}. Proposed sources include superbubbles, massive stellar clusters, young pulsars and unusually energetic supernova explosions \cite{Vieu:2022wsc,Fang:2013cba,Sveshnikova:2003sa}. The relative contributions of Galactic and extragalactic cosmic rays in this energy range remain uncertain, as does the energy at which the extragalactic component becomes dominant \cite{Aloisio:2012ba}. Finally, Population 3 (Pop.~3) is assumed to be of extragalactic origin and dominates the spectrum at the highest energies, with gamma-ray bursts, active galactic nuclei and starburst galaxies among the most promising candidate sources \cite{AlvesBatista:2019tlv}.

In our work, we model Pop.~1 using the state-of-the-art numerical code GALPROP, which solves the transport equations for a given distribution of sources and Galactic propagation parameters, accounting for this spatial dependence. With suitable choices of these parameters, GALPROP reproduces reasonably well the cosmic ray spectra measured at Earth over a broad energy range, from GeV to multi-TeV energies. In our analysis we use the GALPROP version 54 \cite{Strong:1998pw,Vladimirov:2010aq} and we adopt the propagation model described by the template 2\textit{conventional/2D 4 kpc tuned to agree ACE}.

To model Pop.~2 and Pop.~3 we adopt the phenomenological approach based on the H3a and H4a parametrisations~\cite{Gaisser:2011klf, Gaisser:2013bla} of the Hillas model~\cite{Hillas:2005cs}. In the first, the H3a model, Pop.~3 has a mixed composition, with heavier nuclei contributing comparably to protons. In the second, the H4a model, Pop.~3 is replaced by a pure-proton component (Pop.~3$^*$) with a higher cut-off rigidity, so that the UHECR flux is dominated by protons above a few EeV. 

At the location of the Earth, the differential flux for each nuclear species $i\in\left\{p,\, {\rm He},\, {\rm N},\, {\rm Si},\, {\rm Fe}\right\}$ is written as the sum of the three contributions:
\begin{equation}
\frac{d\phi_i}{dE_{i}}=
\frac{d\phi_{i,1}}{dE_{i}}+
\frac{d\phi_{i,2}}{dE_{i}}+
\frac{d\phi_{i,3}}{dE_{i}}
\end{equation}
where $d\phi_{i,1}/dE_{i}$ is provided by GALPROP, whereas
\begin{equation}
\left.
\frac{d\phi_{i,j}}{dE_{i}}
\right|_{z=0}
=
k_{\rm H}
a_{i,j}\,
E_{i}^{-\gamma_{i,j}-1}
\exp\left(
-\frac{E_{i}}{Z_ieR_{c,j}}
\right)\,,
\label{eq:hillas_flux}
\end{equation}
with $j=2,\,3,\,3^*$ for Pop.~2, Pop.3 and Pop.3*, respectively. Here, $R_{c,j}$ is the cutoff rigidity of population $j$, and $a_{i,j}$ and $\gamma_{i,j}$ are the normalization and integral spectral index of species $i$ in population $j$, which can be found in \cref{tab:hillas_params}. The factor $k_{\rm H}$ is an overall normalization used to match the resulting spectrum to the UHECR flux measured by the Pierre Auger Observatory, for which we use $k_{\rm H3a}=0.601$ and $k_{\rm H4a}=0.933$ \cite{Zhang:2026jxo,Zhang:2025rqh}.

\begin{table}[!t]
\centering
\renewcommand{\arraystretch}{1.15}
\begin{tabular}{c c c c c c c c}
\hline
Population & $R_{c,j}$ & Parameter & $p$ & He & N & Si & Fe \\
\hline
Pop.~2
& 30~PV
& $a_{i,2}$
& 20
& 20
& 13.4
& 13.4
& 13.4 \\
&
& $\gamma_{i,2}$
& 1.4
& 1.4
& 1.4
& 1.4
& 1.4 \\
\hline
Pop.~3
& 2~EV
& $a_{i,3}$
& 1.7
& 1.7
& 1.14
& 1.14
& 1.14 \\
&
& $\gamma_{i,3}$
& 1.4
& 1.4
& 1.4
& 1.4
& 1.4 \\
\hline
Pop.~3*
& 60~EV
& $a_{i,3*}$
& 200
& 0
& 0
& 0
& 0 \\
&
& $\gamma_{i,3*}$
& 1.6
& 0
& 0
& 0
& 0 \\
\hline
\end{tabular}
\caption{
Parameters for populations 2 and 3 of the cosmic ray spectrum used for the H3a and H4a models. For each population $j$, the table gives the cutoff rigidity $R_{c,j}$, and, for each nuclear species $i$, the normalization $a_{i,j}$ and the spectral index $\gamma_{i,j}$. Pop.~2 and 3 are taken from the H3a model, Pop.~3* replaces Pop.~3 in the H4a model, and Pop.~1 is replaced by GALPROP.
}
\label{tab:hillas_params}
\end{table}

\section{Dark matter boosted by galactic cosmic rays}
\label{sec:gal}

Cosmic rays propagating through the Galaxy can scatter off DM particles in the Galactic halo, transferring part of their energy and producing a population of boosted DM particles. The differential flux of boosted DM reaching the Earth from all directions can be calculated by integrating the production rate over the Galactic cosmic ray diffusion zone. Following the cylindrical geometry commonly adopted in GALPROP, we approximate the diffusion zone by a cylinder centered on the Galactic center, with radius $R_h=20$ kpc and half-height $z_h=4$ kpc. Accounting for the geometric dilution of the flux from each volume element, we obtain
\begin{equation}
\frac{d\Phi_{\rm DM}^{\rm Gal}}{dT}=\sum_i \int_{\mathcal V_{\rm diff}} \frac{d^3\vec r}{4\pi |\vec r-\vec r_\oplus|^2}\,\frac{\rho_{\rm DM}(\vec r)}{m_{\rm DM}}\int_{T_i^{\min}}^\infty dT_i\,\frac{d\sigma_{{\rm DM},i}}{dT} (T_i,T) \left[\frac{d\phi_{i,1}(\vec r)}{dT_i}+\frac{d\phi_{i,2}(\vec r)}{dT_i}\right],
\label{eq:Galactic_BDM_flux}
\end{equation}
where $\vec r_\oplus$ denotes the position of the Earth and $\rho_{\rm DM}(\vec r)$ is the Galactic DM density, for which we adopt a Navarro-Frenk-White profile~\cite{
Navarro:1995iw,Navarro:1996gj} 
\begin{equation}
\rho_{\rm DM}(r)=\frac{\rho_s}{(r/r_s)(1+r/r_s)^2},
\end{equation}
with scale radius $r_s=20~{\rm kpc}$ and normalization $\rho_s=0.33~{\rm GeV\,cm^{-3}}$. Further, $d\phi_{i,1}(\vec r)/dT_i$ and $d\phi_{i,2}(\vec r)/dT_i$ are the differential cosmic ray fluxes of species $i$ associated with Pops.~1 and 2. The spatially dependent flux of Pop.~1 is obtained from GALPROP, whereas in view of the unknown origin of the flux from Pop.~2, we assume that it is homogeneous within the diffusion zone for simplicity. The lower limit in the integral over $T_i$, $T_i^{\rm min}$, is the minimum cosmic ray kinetic energy required to produce a DM particle with kinetic energy $T$, which is given by: 
\begin{equation}
T_i^{\rm min}=\frac{1}{2}\left(T-2m_i+\sqrt{(2m_i-T)^2+\frac{2T(m_i+m_{\rm DM})^2}{m_{\rm DM}}}\right).
\label{eq:tmin1}
\end{equation}
Lastly, $d\sigma_{\rm DM,i}/dT_i$ is the DM-nucleus differential scattering cross section. In our analysis, we will consider spin-independent (SI) interactions. At sufficiently large masses and/or kinetic energies, the de Broglie wavelength associated with the momentum transfer becomes comparable to or smaller than the nuclear radius. As a result, the scattering loses coherence across the nucleus, and interactions with individual nucleons become increasingly relevant. As shown in ~\cite{Bednyakov:2018mjd,Bednyakov:2021bty}, this effect can be accounted for by expressing the cross section as a sum of a coherent and incoherent part, 
\begin{align}
 \frac{d\sigma_{\DM,i}}{dT} = \left(\frac{d\sigma_{\DM,i}}{dT}\right)_{\rm coh}+\left(
\frac{d\sigma_{\DM,i}}{dT}\right)_{\rm inc}\, ,
 \label{eq:diff_cross_section}
\end{align}
where
\begin{align}
    \label{eq:diff_scat_sigma}
    \left(\frac{d\sigma_{\DM,i}}{dT}\right)_{\rm coh}
    &=\frac{\sigma^{\rm coh}_{{\rm SI},{i}}}{T^{\rm max}}|F_{{\rm SI},{i}}(q^2)|^2,
    \\
    \left(\frac{d\sigma_{\DM,i}}{dT}\right)_{\rm inc}
    &=\frac{\sigma^{\rm inc}_{\rm SI, i}}{T^{\rm max}}\left(1-|F_{{\rm SI},{i}}(q^2)|^2\right)\,,
    \end{align}
with the momentum transfer given by $q=\sqrt{2 m_\DM T}$ and
\begin{equation}
T^{\rm max}=\frac{2 m_\DM (T_i^2+2m_i T_i)}{(m_i+m_\DM)^2+2m_\DM T_i}.
     \label{eq:Tmax}
\end{equation}
For the nuclear form factor we adopt the dipole approximation: 
\begin{equation}
\label{eq:form_factor}
    F_{{\rm SI,i}}(q^2)
    =
    \left(
    1+\frac{q^2}{\Lambda_{i}^2}
    \right)^{-2},
\end{equation}
with
$\Lambda_{i}\simeq 0.843\, \mathrm{GeV}
\left(
0.8791\,{\rm fm}/R_{i}
\right)$,
and $R_{i}$ is the charge radius of the target nucleus $i$ in the CR spectrum \cite{Angeli:2004kvy}.
Lastly, the quantities $\sigma^{\rm coh}_{{\rm SI},i}$ and $\sigma^{\rm inc}_{{\rm SI},i}$ denote, respectively, the normalization factors of the coherent and incoherent contributions to the SI scattering cross section, which we cast in terms of the DM-proton cross section as:
\begin{align}
\sigma^{\rm coh}_{{\rm SI},{i}} &=
    \sigma_{\DM,p}\Big(\frac{\mu_{i}}{\mu_p}\Big)^2A_{i}^2,
  \\
\sigma^{\rm inc}_{{\rm SI},{i}}&=\sigma_{\DM,p}\ A_{i}.
\end{align}
Here, $\mu_i$ is the reduced mass of the DM particle and the CR nucleus $i$ with mass number $A_i$, and $\mu_p$ is the DM-proton reduced mass.

The fluxes of DM particles boosted by Galactic cosmic rays are shown as dashed lines in \cref{fig:BDMH3,fig:BDMH4} for three representative DM masses, $m_\DM=10^{-3},\,10^{-1}$ and $10¹$~GeV, and for a fixed DM-proton scattering cross section $\sigma_{\DM,p}=10^{-30}\,{\rm cm}^2$. The Galactic contribution is the same in both figures, since the H3a and H4a parametrizations adopted in our analysis differ only in the description of the extragalactic cosmic ray population. The spectrum $T\,d\Phi_{\DM}^{\rm Gal}/dT$ peaks at kinetic energies of the order of the DM mass for $m_{\DM}\lesssim10^{-1}$~GeV. As the DM mass increases, the peak shifts towards larger kinetic energies and the normalization of the flux decreases by several orders of magnitude. The latter is a consequence of both the smaller number density of DM particles in the Galactic halo and the smaller flux of cosmic rays capable of transferring the required kinetic energy to the DM particles.

\section{ Dark matter boosted by extragalactic cosmic rays}
\label{sec:EG}

DM particles can also be boosted by extragalactic cosmic rays throughout the cosmological history. The number of DM particles up-scattered by Pop.~3 cosmic rays per unit proper time, unit proper volume and unit DM kinetic energy at redshift $z$ is 
\begin{equation}
    \frac{dN_{\rm BDM}}{dV\,dt\,dT_{z}} = \frac{\rho_{\rm DM}(z)}{m_\DM} \sum_i 
    \int_{T_i^{\rm min}}^{\infty}
    dT_i \, \frac{d\sigma_{{\rm DM}, i}}{dT_{z}}(T_i,T_z) \, \frac{d\phi_{i,3}}{dT_i}(z) ,
    \label{eq:BDM_rate}
\end{equation}
where $\rho_\DM(z) = \rho_{\DM,0}\,(1+z)^3$ is the proper DM density, with $\rho_{\DM,0} \simeq 1.26 \times 10^{-6}\,{\rm GeV \,cm^{-3}}$, $d\phi_{i,3}/dT_i(z)$ is the differential flux of CR species $i$ from Pop.~3 at redshift $z$, $d\sigma_{\DM,i}/dT_{z}$ is the differential scattering cross-section, $T_i^{\rm min}(T_{z})$  is the minimum CR kinetic energy required to produce a DM particle with kinetic energy $T_z$, and is given by Eq.~\eqref{eq:tmin1} with $T$ replaced by $T_z$.

In a spatially flat Universe, the proper volume element is $dV = R(z)^3 \chi^2\, d\chi\, d\Omega$, where $R(z)$ is the scale factor at emission, $\chi$ the comoving radial coordinate and $d\Omega$ the solid-angle element. Finally, $d\phi_{i,3}/dT_i(z)$ is the differential flux of Pop.~3 cosmic rays at the redshift $z$, that we calculate by rescaling the present-day spectrum using the normalized source evolution function, $f_s(z)$,
\begin{equation}
\frac{d\phi_{i,3}}{dE_i}(z)
=f_s(z)\left.\frac{d\phi_{i,3}}{dE_i}\right|_{z=0}\,.
\label{eq:hillas_redshift}
\end{equation}
We consider three benchmark source candidates and their corresponding redshift evolutions. These parametrizations are widely used in the literature (see, e.g. ,~\cite{Kotera_2010} for their application to cosmogenic neutrinos) and span a representative range of evolution scenarios for candidate UHECR sources. The three source models and their evolution functions are summarized below.
\begin{itemize}
    \item Gamma-ray bursts (GRBs) or young magnetars. For these sources, we adopt the following parametrization~\cite{Le:2006pt}: 
\begin{equation}
f_{\rm GRB}(z)=\frac{1+a_2 z/a_1}{1+(z/a_3)^{a_4}}\,.
\end{equation}
The conservative (lower) case corresponds to  $a_1=0.015$, $a_2=0.12$, $a_3=3.0$, and $a_4 = 1.3$, and the aggressive (upper) case to $a_1=0.011$, $a_2=0.12$, $a_3 = 3.0$, and $a_4=0.5$.
    \item Active Galactic Nuclei (AGNs). These are candidates for continuous sources of UHECRs. Quasi-stellar objects (QSOs) are a class of AGNs whose redshift distribution can be used to describe the cosmological evolution of this source population. In particular, radio galaxies of Fanaroff-Riley type I (FRI) and II (FRII) have been discussed as potential accelerators. Their redshift distribution is parametrized as~\cite{2002A&A...386...97J}: 
\begin{equation}
\log_{10}f_{\rm QSO}(z)=a_1 z-a_2 z^2+a_3 z^3-a_4 z^4\,,
\label{eq: QSO_CR}
\end{equation}
with $a_1$=2.704, $a_2$=1.145, $a_3$=0.1796, and $a_4$=0.01019.
     \item Starburst galaxies. These galaxies undergo intense star formation activity, which can be traced by the star formation rate (SFR). Thus, the SFR can be used as a proxy for the evolution of the UHECR source population, and can be parameterized as~\cite{Hopkins:2006bw}:
\begin{equation}
\log_{10} f_{\mathrm{SFR}}(z) =
\begin{cases}
a \log_{10}(1+z) & z \leq 1.04,\\
c \log_{10}(1+z) + d-b & 1.04 < z \leq 4.48,\\
e \log_{10}(1+z) + f-b & 4.48 < z \leq 6.
\end{cases}
\end{equation}
with $a=3.28, b=-1.82, c=-0.26, d=-0.724, e=-8.0$, and $f=4.99$.
     
\end{itemize}

%%%%%%%%%%%%%%%%%%%%%%%%%%%%%%

\begin{figure}[!t]
    \centering
    \includegraphics[width=0.6\linewidth]{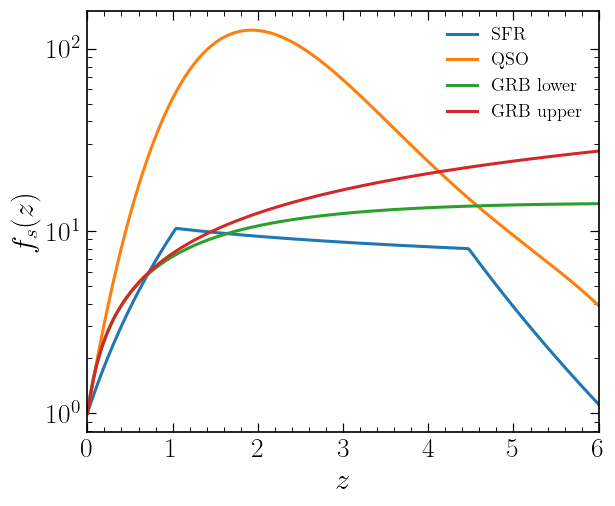}
    \caption{Redshift evolution of the source emissivity, normalised at $z=0$, for the different models described in the main text.}
    \label{fig:sourceev}
\end{figure}

%%%%%%%%%%%%%%%%%%%%%%%%%%%%

The normalized redshift evolution functions for the different UHECR source models are shown in \cref{fig:sourceev}. At low redshift, the GRB evolution closely follows the SFR, as expected, up to differences related to the metallicity dependence and the fraction of the high-mass stars that are GRB progenitors. However, in order to fit the GRB data from the \textit{Swift} catalogue, the GRB evolution exhibits a monotonic increase, before flattening at higher redshifts (see the discussion in ~\cite{Le:2006pt}). The QSO evolution differs markedly from both the GRB and SFR evolutions: it peaks at around $z=2$, reaching values approximately one order of magnitude higher than those of the SFR and GRB models, and then declines. This peak is consistent with the redshift at which the activity of the AGN population is maximal.

Finally, the differential flux of DM particles at redshift $z=0$ arriving at Earth with kinetic energy $T$ is calculated from the number of boosted DM particles generated at comoving distances within $\chi_{\rm max}$, traversing the surface $dS_0$ during the time $dt_0$: 
\begin{align}
\frac{d\Phi^{\rm EG}}{dT}&\equiv\frac{dN_{\rm BDM}}{dt_0 dS_0 dT}=\int d\Omega\int_0^{\chi_{\rm max}} d\chi\,\frac{R(z)^3\chi^2}{A(0)}\frac{dN_{\rm BDM}}{{ dV} dt dT_z}{\frac{dT_z}{dT}\frac{dt}{dt_0}}\nonumber\\
   &=\int_0^{\chi_{\rm max}} d\chi\frac{R(z)^3 }{R(0)^2}\frac{\rho_{\rm DM}(z)}{m_\DM} \; \sum_i\int_{T_i^{\rm min}}^{\infty}   dT_i \frac{d\sigma_{\DM,i}}{dT_z}(T_i,T_z) \,\frac{d\phi_{i,3}}{dT_i}(z) \frac{dT_z}{dT} \frac{dt}{dt_0},
\label{eq:flux_prev}
\end{align}where in the second step we have replaced the proper area suppressing the flux at redshift $z=0$ by $A(0)=4\pi R(0)^2 \chi^2$, and where the scale factors at different redshifts are in the relation $R(z)=R(0)/({1+z})$. In this expression the differential cross-section is expressed in terms of $T_i$ and $T_z$, although it can be cast in terms of the DM kinetic energy today using
\begin{align}
T_{z}&=\sqrt{m_\DM^2+(1+z)^2 \,T (T+2m_\DM)}-m_\DM.
\label{eq:redshift_kinetic}
\end{align}

Solving the geodesic equation for the DM particle one obtains
\begin{align}
    \frac{d t}{dt_0}&=    \left(\frac{dT_z}{dT}\right)^{-1} ,\\
    d\chi&= \frac{dz}{R(0)H(z)} \sqrt{1-\left(\frac{m_\DM}{T_{z}+m_\DM}\right)^2},
\end{align}
where the Hubble parameter as a function of redshift is given by $H(z)=H_0\sqrt{(1+z)^3 \Omega_m + \Omega_{\Lambda}}$, with $\Omega_\Lambda=0.685$, $\Omega_m=1-\Omega_{\Lambda}$ and $H_0\simeq 67 \; \rm km \,s^{-1} \,Mpc^{-1}$ \cite{Planck:2018vyg}.

Substituting into Eq.~(\ref{eq:flux_prev}) and using  Eq.~(\ref{eq:hillas_redshift}) we finally obtain
\begin{align}
   \frac{d\Phi^{\rm EG}}{dT}&=\frac{\rho_{\DM,0}}{m_{\DM}} \int_0^{z_{\rm max}} dz\frac{f_s(z)}{ H(z)} 
   \sqrt{1-\left(\frac{m_\DM}{T_{z}+m_\DM}\right)^2}
   \; \sum_i\int_{T_i^{\rm min}}^{\infty}   dT_i \frac{d\sigma_{\DM,i}}{dT_z}(T_i,T_z)\,\frac{d \phi_{i,3}}{d T_i}\bigg |_{z=0} 
   \label{eq:dm_flux_at_earth}
\end{align}
In our numerical analysis, we adopt $z_{\rm max}=6$, although we have checked that the results do not change substantially when increasing $z_{\rm max}$. 

\begin{figure}[!t]
    \centering
    \includegraphics[width=\linewidth]{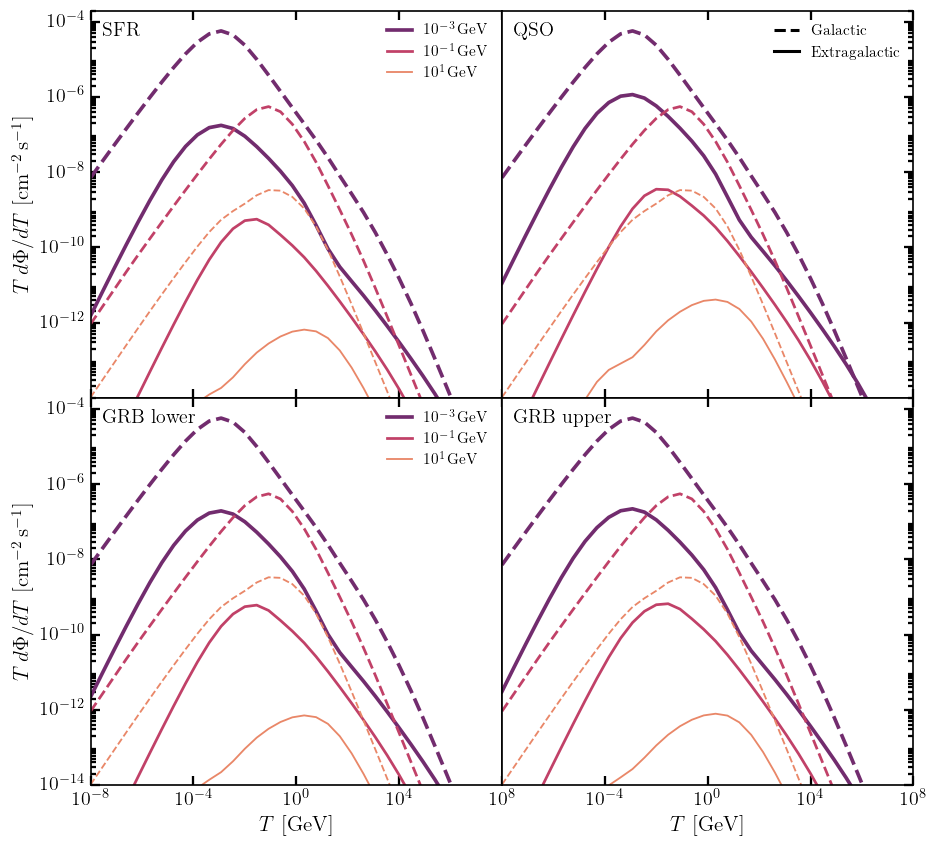}
  
    \caption{BDM fluxes obtained using the H3a parametrisation (mixed composition) for different DM masses and fixed DM-proton cross section $\sigma_{\DM,p }=10^{-30}$~cm${}^2$, using the redshift evolution models described in the main text: SFR (top left panel), QSO (top right panel), conservative GRB (bottom left panel) and aggressive GRB (bottom right panel).  }
    \label{fig:BDMH3}
\end{figure}

\begin{figure}[!t]
    \centering
    \includegraphics[width=\linewidth]{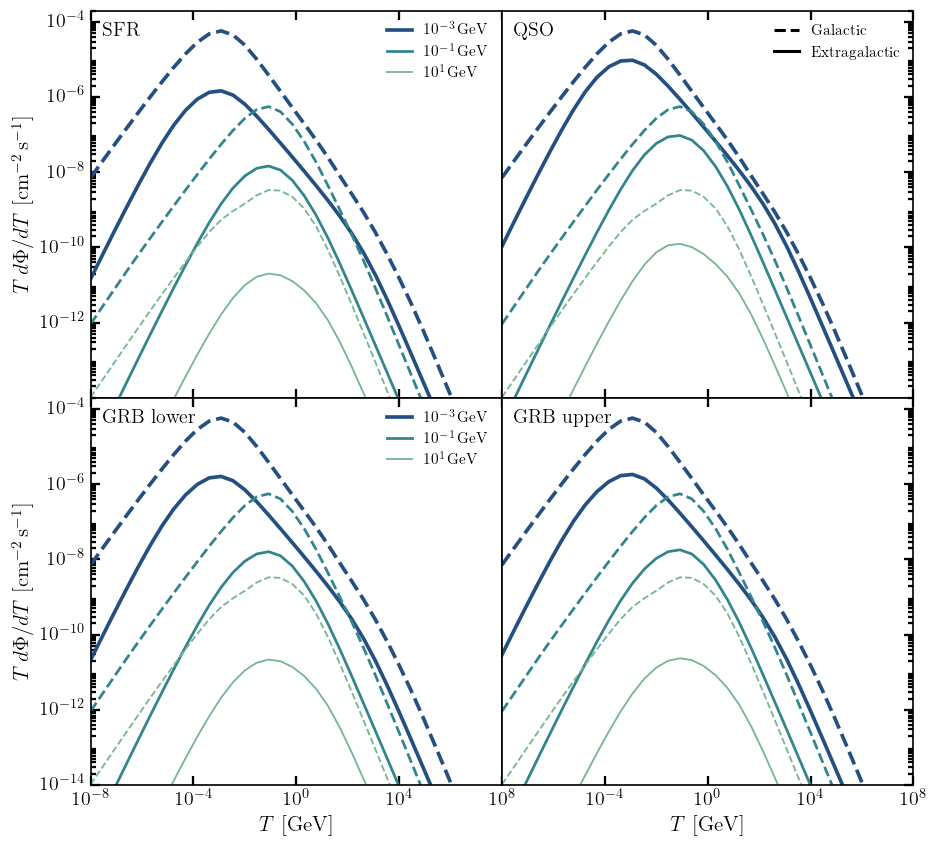}
    \caption{Same as Fig.~\ref{fig:BDMH3} but for the H4a parametrisation. }
    \label{fig:BDMH4}
\end{figure}

The fluxes of DM particles boosted by extragalactic cosmic rays are shown as solid lines in \cref{fig:BDMH3,fig:BDMH4} for the H3a and H4a parametrizations, respectively, and for the same choices of DM masses and scattering cross section as in the previous section. Among the source evolution models considered, the QSO scenario yields the largest fluxes, due to the larger abundance of cosmic rays at intermediate redshifts, whereas the SFR and the two GRB scenarios yield comparable fluxes. 

The results also depend significantly on the assumed composition and energy spectrum of the extragalactic cosmic rays, with the mixed composition of the H3a model generally yielding smaller fluxes than the pure-proton composition of the H4a model. This reflects the interplay between the energy spectra of the different nuclear species and their scattering cross sections with DM particles. Interestingly, despite the much smaller DM density in the intergalactic medium compared to that in the Galactic halo, the extragalactic contribution can be comparable to the Galactic one, especially for the QSO evolution and for light DM particles. Nevertheless, for most of the scenarios and kinetic energies considered, the Galactic contribution dominates the boosted DM flux.
 
\section{Searches for cosmic ray-boosted dark matter}
\label{sec:DD}
The up-scattered DM particles can acquire sufficient kinetic energy to produce detectable signals in DM and neutrino experiments. In this section, we derive the constraints on the scattering cross section and present projections for future experiments.

DM detectors are located underground in order to reduce the backgrounds. On their way to the detector, DM particles will scatter off the elements of the Earth's crust, leading to an attenuation of the BDM flux. If the DM-nucleus scattering cross section is sufficiently large, the degradation in energy could render the BDM component undetectable. To model the attenuation, we will use the simplified approach of Refs.~\cite{Bringmann:2018cvk,Ema:2018bih,Ema:2020ulo} (more refined approaches using Monte Carlo simulations can be found, e.g., ~\cite{Xia:2021vbz}).

Consider a BDM particle arriving at Earth with energy $T$. Its energy loss when propagating through the Earth's crust is determined by the energy transferred to the nuclei encountered along its trajectory. Assuming that the energy lost by the DM particle in each collision equals the recoil energy of the target nucleus, its energy evolution as a function of the travelled distance, $x$, is described by
\begin{equation}
    \frac{dT}{dx}=-\sum_k n_k \int_0^{T_k^{\rm max}}\,\frac{d\sigma_{\DM,k}}{dT_k}\, T_k\, dT_k\, , 
    \label{eq:att_gen}
\end{equation}
where $n_k$ denotes the number density of nuclear species $k$, and $T_k$ is the kinetic energy transferred to the target nucleus in a single collision. The crustal composition is taken from ~\cite{Wulandari:2003cr}. The expression for the  DM-nucleus differential scattering cross section in terms of the kinetic energy of the nucleus, $d\sigma_{\DM,k}/{dT_k}$, can be obtained from \cref{eq:diff_cross_section} by swapping the roles of the DM particle and the nucleus, since now the former is the projectile and the latter the target. Likewise, the maximum nuclear recoil energy kinematically allowed in elastic scattering is given by
\begin{equation}
     T_k^{\rm max}(T)=\frac{2 m_k (T^2+2m_\DM T)}{(m_k+m_\DM)^2+2m_k T}\, ,
\end{equation}
and the momentum transfer is $q=\sqrt{2m_kT_k}$.

\begin{figure}[!t]
    \centering
    \includegraphics[width=\linewidth]{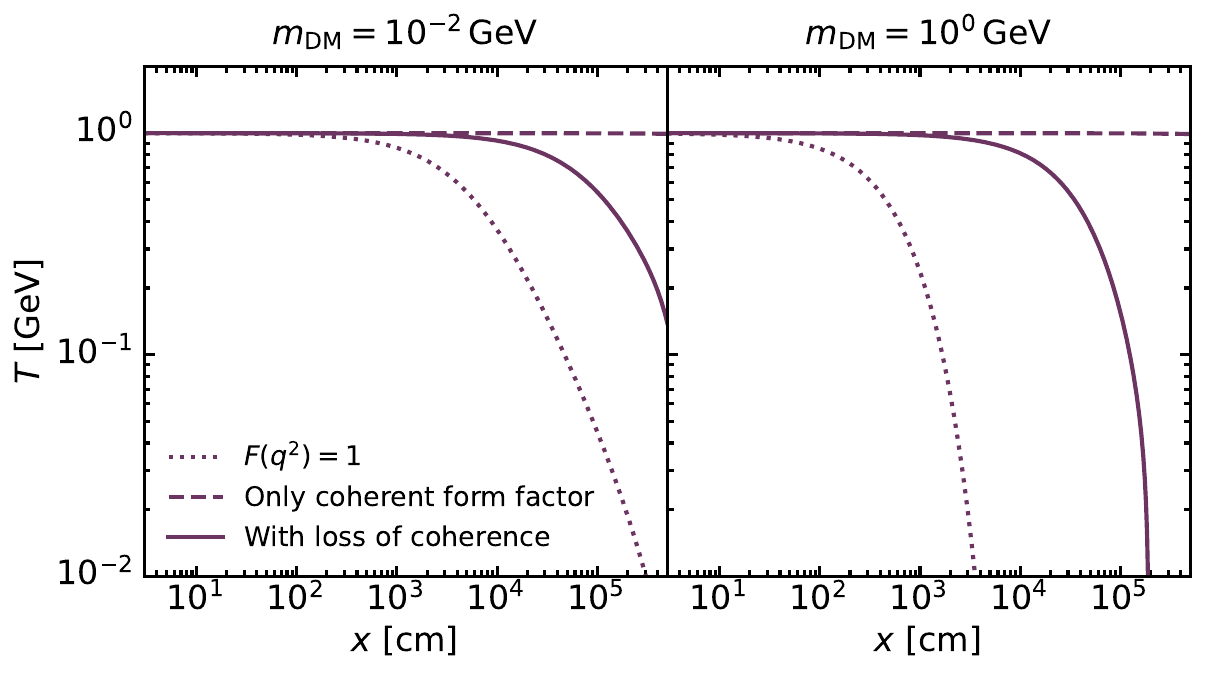}
    \caption{Comparison of the DM kinetic energy $T$ after propagation through the Earth as a function of the travelled distance $x$, for $m_\DM=10^{-2}$~GeV (left) and $m_\DM=10^0$~GeV (right), assuming an initial kinetic energy of $1$~GeV and a DM-proton scattering cross section $\sigma_{\DM,p}=10^{-28}\,\mathrm{cm}^2$. The solid, dashed, and dotted lines correspond to the calculation including both coherent and incoherent scattering contributions, the coherent contribution only, and the form factor set to unity, 
    %$F(q^2)=1$, 
    respectively.} 
    \label{fig:att_ex}
\end{figure}

Separating the coherent and incoherent contributions of the scattering cross section (as in \cref{eq:diff_cross_section}), \cref{eq:att_gen} can be expressed as
\begin{equation}
    \frac{dT}{dx}=-\sigma_{\DM,p }\; \sum_k \frac{n_k}{T^{\rm max}_k(T)} \Bigg[  \Big( \frac{\mu_{k}}{\mu_p}
    \Big)^2 
    A_{k}^2 \,g_k(T)+ A_k \Bigg(\frac{\big(T^{\rm max}_k\big)^2}{2} \,- g_k(T)\Bigg)\Bigg]\,.
    \label{eq:attfinal}
\end{equation}
where, following the notation of ~\cite{Xia:2021vbz}, we have defined
\begin{equation}
    g_k(T)= \int_{0}^{T_k^{\rm max}}\,F_{\rm SI}^2(q^2)\,T_k\,dT_k\,,
\end{equation}
which captures the recoil energy dependence of the SI nuclear form factor. For the dipole form factor adopted here (see \cref{eq:form_factor}), this integral can be evaluated analytically.
We solve this equation to determine the BDM energy as a function of the propagation distance through the Earth's crust.  In \cref{fig:att_ex}, we compare the resulting energy-loss trajectories with those obtained when only coherent scattering is included and when the nuclear form factor is set to unity.

%%%%%%%%%%%%%%%%%%%%%%%%%%%%%

%%%%%%%%%%%%%%%%%%%%%%%%%%%%%

After travelling through Earth's crust, BDM particles can reach the detector at a depth $x_{\rm det}$ with kinetic energy $T_{x_{\rm det}}$ and deposit part of their energy, leading to a potentially detectable number of recoil events.  The differential scattering rate per unit detector mass and per nuclear recoil energy $T_k$ can be written as 
\begin{equation}
\label{eq:theorate}
    \frac{dR}{dT_k}= \frac{1}{m_k}\int_{T(T_{x_{\rm det}}^\mathrm{min})}^\infty \;dT \frac{d\sigma_{\DM,k}}{d T_k}\Big(T_{x_{\rm det}}(T),T_k\Big)\,\frac{d\Phi}{dT}\, .
\end{equation}
Here, $d\Phi/dT$ is the BDM flux arriving at Earth, obtained as the sum of the galactic and the extragalactic contributions, given by \cref{eq:Galactic_BDM_flux} and \cref{eq:dm_flux_at_earth}, respectively. The integration extends over all incident BDM energies capable of producing a recoil of energy $T_k$ at the detector. The lower integration limit, $T(T_{x_{\rm det}}^\mathrm{min})$, denotes the initial BDM kinetic energy required for the particle to reach the detector at depth $x_{\rm det}$ with the minimum energy $T_{x_{\rm det}}^\mathrm{min}$ needed to produce a recoil of energy $T_k$. The corresponding minimum energy at arrival, $T_{x_{\rm det}}^\mathrm{min}$, is determined by exchanging the roles of projectile and target in Eq.~(\ref{eq:tmin1}).

\begin{figure}[!t]
    \centering
    \includegraphics[width=\linewidth]{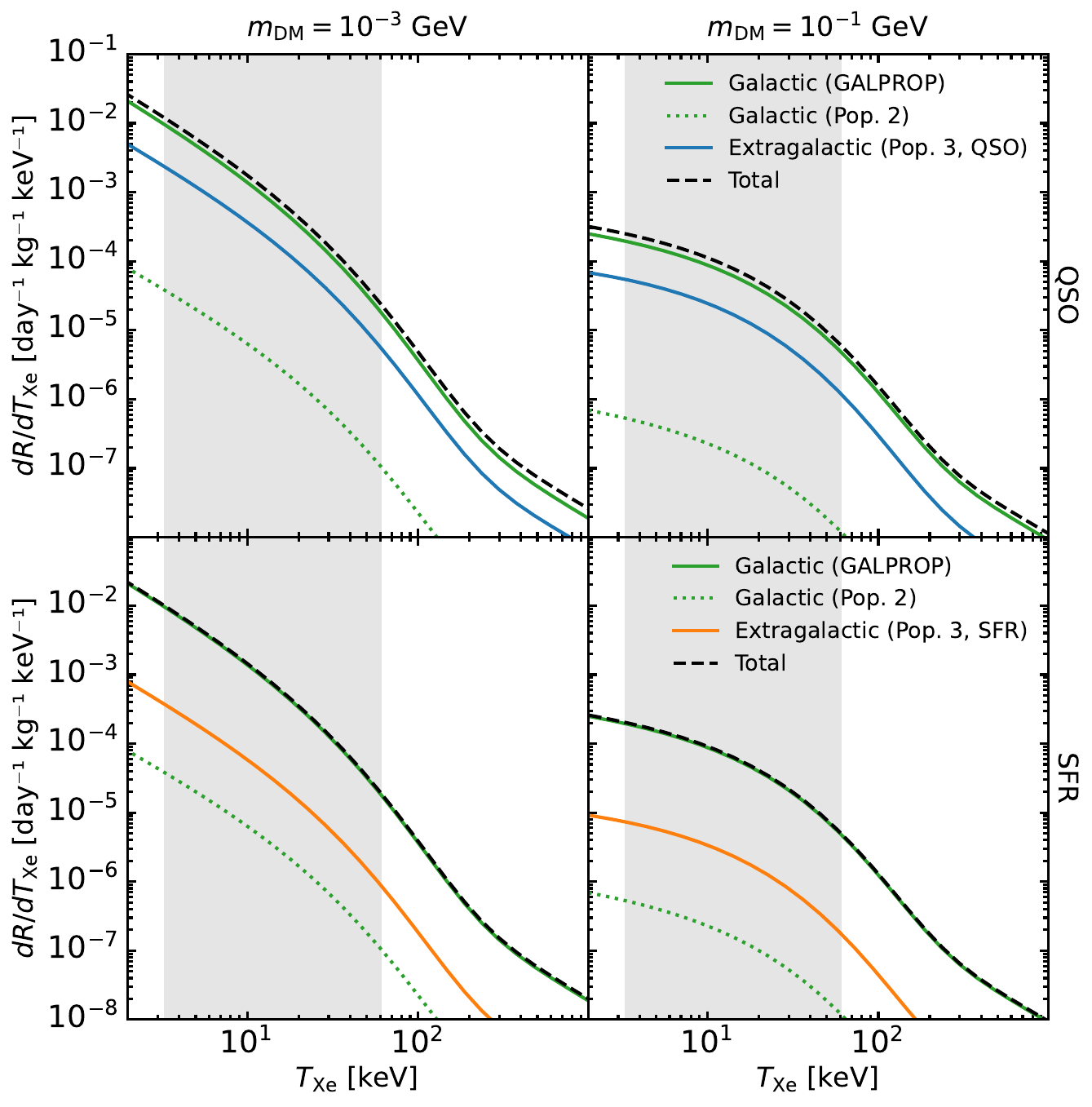}
    \caption{Contributions to the differential recoil rate in a xenon detector from DM particles boosted by Galactic and extragalactic cosmic rays, for a DM-proton scattering cross section $\sigma_{\DM,p}=10^{-30}~\mathrm{cm}^2$ and DM masses $m_\DM=10^{-3}$~GeV (left panels) and $m_\DM=10^{-1}$~GeV (right panels). The extragalactic component (Pop.~3) is computed assuming the QSO (top panels, blue solid lines) and SFR (bottom panels, orange solid lines) source for the H4a parametrization. The Galactic contribution is split into the GALPROP cosmic-ray flux (solid green lines) and the Pop.~2 component (dotted green lines). Black dashed lines show the total rate. The grey band indicates the XENONnT energy region of interest, $[3.3,\,60.5]$~keV.}
    \label{fig:bdm_comparison}
\end{figure}

In \cref{fig:bdm_comparison}, we present the differential recoil rate as a function of the recoil energy, $T_{\mathrm{Xe}}$, for a xenon target detector, considering two DM masses, $m_\DM=10^{-3}~\mathrm{GeV}$ (left panels) and $m_\DM=10^{-1}~\mathrm{GeV}$ (right panels), and fixing the DM-proton scattering cross section to $\sigma_{{\rm DM},p}=10^{-30}~\mathrm{cm}^2$. We show separately the contributions from the three cosmic ray populations, adopting for the extragalactic component the QSO (upper panels) and SFR (lower panels) source evolution scenarios. For the two DM masses considered, the differential recoil rate is dominated by the contribution from Galactic cosmic rays associated with Pop.~1. The contribution from extragalactic cosmic rays (Pop.~3) is significantly larger than that from the higher-energy Galactic cosmic rays (Pop.~2), particularly for the QSO evolution scenario. 

%\AI{***OLD*** In \cref{fig:bdm_comparison}, we present the differential recoil rate as a function of the recoil energy, $T_{\mathrm{Xe}}$, for a xenon target detector, considering two DM masses, $m_\DM=10^{-3}~\mathrm{GeV}$ (left panel) and $m_\DM=1~\mathrm{GeV}$ (right panel), and fixing the DM-proton scattering cross section to $\sigma_{{\rm DM},p}=10^{-30}~\mathrm{cm}^2$. The blue and orange curves correspond to the QSO and SFR source evolution scenarios, respectively. For comparison, the Galactic contribution is shown for two choices of the DM density profile in the halo: NFW~\cite{Navarro:1995iw,Navarro:1996gj}, and isothermal~\cite{Bahcall:1980fa,Begeman:1991iy}. As expected, the SFR scenario, which yields a more conservative prediction for the extragalactic BDM flux, consistently leads to a lower differential rate than the QSO scenario across the recoil energy range considered. This difference reflects the dependence of the predicted event spectrum on the assumed source evolution and persists for both DM masses shown.****}

%%%%%%%%%%%%%%%%%%%%%%%%%%%%%

%%%%%%%%%%%%%%%%%%%%%%%%%%%%

To evaluate the sensitivity of existing and upcoming experiments, we calculate the total event rate $R$ by integrating the differential rate over the recoil energy range considered by each experiment, $[T_k^\mathrm{min},T_k^\mathrm{max}]$, summing over the different target nuclei $k$, and weighted by their mass fractions $\xi_k$:
\begin{equation} \label{eq:totalrate}
    R = \sum_k {\xi_k}\int_{T_{k}^{\rm min}}^{T_{k}^{\rm max}}
    \frac{dR}{dT_k}\,dT_k\, .
\end{equation}
The total rate is converted into an expected event count, $N_{\rm exp}$, by multiplying $R$ by the exposure of the experiment. Finally, to derive constraints on the DM-proton scattering cross section, we compare the predicted BDM event rate with the experimental sensitivity inferred from published direct detection limits. Following the procedure of ~\cite{Bringmann:2018cvk}, we translate the upper limits on the SI DM-nucleon cross section reported by the experimental collaborations in the heavy DM regime into an equivalent upper bound on the event rate (see Appendix~\ref{sec:derivationoflimits} for details).

\begin{figure}[t]
    \centering
    \includegraphics[width=0.75\linewidth]{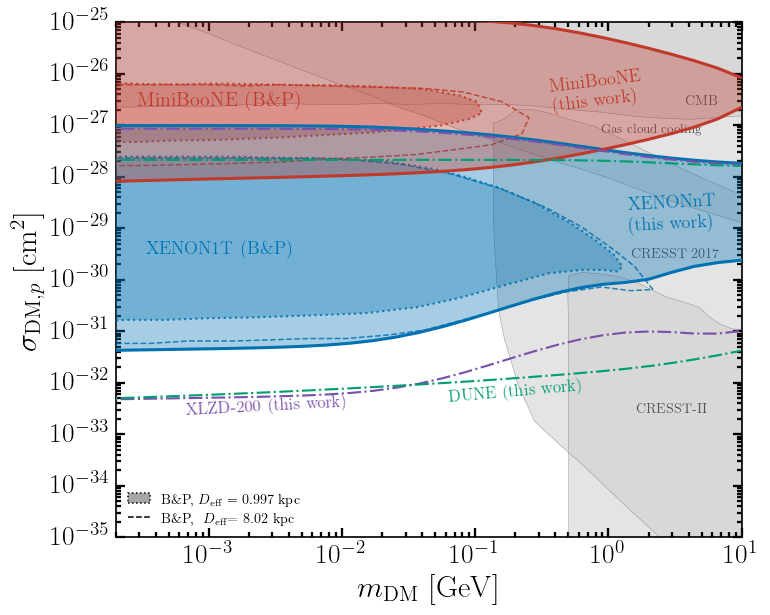}
    \caption{Exclusion bounds and projections for the QSO evolution, using the UHECRs flux described by H4a model, compared to the results of Bringmann and Pospelov (B\&P)~\cite{Bringmann:2018cvk}. The plot also shows for comparison the limits from  CRESST using the SHM \cite{CRESST:2015txj,CRESST:2017ues}, CMB observations \cite{Xu:2018efh} and gas-cloud cooling \cite{Bhoonah:2018wmw}.}
    \label{fig:bounds2}
\end{figure}

In \cref{fig:bounds2}, we present the regions of the parameter space excluded by the non-observation of a BDM signal in XENONnT~\cite{XENON:2025vwd} (blue region) and MiniBooNE~\cite{MiniBooNE:2020pnu} (red region), as well as the projected sensitivities of DUNE~\cite{DUNE:2015lol} (green lines) and XLZD~\cite{XLZD:2024nsu} (purple lines), the latter assuming an exposure of $200$~ton~yr. The plot assumes the H4a parametrization and the QSO source evolution for the extragalactic cosmic rays (qualitatively similar results are obtained for other models of the extragalactic cosmic-ray flux). For comparison, we also show the results obtained following the approach of Ref.~\cite{Bringmann:2018cvk} {\color{teal} for effective distances $D_\mathrm{eff}=0.997$~kpc (dotted lines) and $D_\mathrm{eff}=8.02$~kpc (dashed lines)}, as well as existing constraints (grey regions) from observations of the cosmic microwave background~\cite{Xu:2018efh}, gas-cloud cooling~\cite{Bhoonah:2018wmw}, and direct detection searches by CRESST~\cite{CRESST:2015txj,CRESST:2017ues}.

For small DM masses, the lower boundary of the region excluded by XENONnT is very similar to that obtained following the approach of Ref.~\cite{Bringmann:2018cvk}  for $D_\mathrm{eff}=8.02$~kpc, suggesting that the commonly adopted benchmark value of $D_\mathrm{eff}=1$~kpc is overly conservative.  
On the other hand, significant differences arise at larger DM masses and scattering cross sections. These differences are associated with the modelling of the Galactic cosmic ray flux and, importantly, with the treatment of DM-nucleus scattering. As discussed in connection with \cref{fig:att_ex}, the inclusion of nuclear form factors and incoherent scattering can substantially modify the attenuation of the BDM flux during its propagation through the Earth and, consequently, the upper boundary of the exclusion regions. It is also noteworthy that neutrino experiments provide complementary sensitivity at large scattering cross sections, where the BDM flux can be strongly attenuated before reaching deep underground detectors.

%%%%%%%%%%%%%%%%%%%%%%%%%%%%%%%%%%%%%%%%%%%%%%%
\section{Conclusions}
\label{sec:conclusions}
%%%%%%%%%%%%%%%%%%%%%%%%%%%%%%%%%%%%%%%%%%%%%%%

We have investigated the production of boosted dark matter (DM) by cosmic rays across the whole energy spectrum, from Galactic cosmic rays at lower energies to ultra-high-energy cosmic rays (UHECRs) of extragalactic origin, which can scatter off DM throughout cosmic history. To account for the uncertainties in the composition and sources of UHECRs, we have modelled their spectrum using the Hillas model, considering both mixed and pure proton compositions, and adopted three benchmark scenarios for their redshift evolution, bracketing the range of behaviours expected for different candidate source populations. We find that the predicted extragalactic boosted DM (BDM) flux depends strongly on the assumed source evolution and on the UHECR composition. In particular, the quasar (QSO) evolution scenario leads to significantly larger fluxes than those obtained assuming the star formation rate (SFR) or gamma-ray burst (GRB) evolutions. Nevertheless, for most of the scenarios and kinetic energies considered, the Galactic contribution dominates the BDM flux.

Our calculation of the BDM flux also incorporates the loss of coherence in the scattering by energetic cosmic rays (Galactic and extragalactic), by including coherent and incoherent contributions to the scattering cross section. We have consistently incorporated these effects in the calculation of the attenuation of the BDM flux during its propagation through the Earth. We find that the treatment of nuclear form factors can significantly affect the energy losses and, consequently, the predicted event rates in underground detectors, particularly at large DM-proton scattering cross sections.

Using these flux predictions and XENONnT and MiniBooNE data, we have derived constraints on the spin-independent (SI) DM-proton scattering cross section. We have also calculated the expected sensitivities of the future XLZD and DUNE experiments. We find that the sensitivity of these experiments is largely determined by the contribution from Galactic cosmic rays at lower energies (Pop.~1), with the inclusion of the higher-energy Galactic (Pop.~2) and extragalactic (Pop.~3) populations leading only to a modest improvement, even for the QSO evolution scenario, which yields the largest extragalactic contribution. We also find that neutrino experiments provide complementary sensitivity at large scattering cross sections, where the BDM flux can be strongly attenuated before reaching deep underground detectors.

%%%%%%%%%%%%%%%%%%%%%%%%%%%%%%%%%%%%%%%%%%%%%%%
\section*{Acknowledgements}
%%%%%%%%%%%%%%%%%%%%%%%%%%%%%%%%%%%%%%%%%%%%%%%
The work of AM is supported by the Collaborative Research Center SFB1258.  DAG and DC acknowledge support from the Spanish Agencia Estatal de Investigaci\'on through the grant PID2024-155874NB-C22 (TheDeAs), from the Spanish Research Council (CSIC) through the mobility grant IMOVE24162, and from the R\&D\&I Project CEX2025-001574-S, funded by the Spanish MICIU/AEI/10.13039/501100011033 within the research line Origin and Composition of the Universe: Astroparticles and Cosmology (Astro/Cosmo). DAG acknowledges the hospitality of the Technical University of Munich, where this work was initiated.

\appendix

\section{Derivation of limits} \label{sec:derivationoflimits}
\label{sec:limits}

In this appendix, we give a brief summary of our calculation of the limits presented in Section~\ref{sec:DD}.
\paragraph{Xenon-target direct detection}  
Following ~\cite{Bringmann:2018cvk}, we recast the limits for heavy DM cross sections on nucleons as a function of the DM mass. 
Assuming a non-relativistic DM velocity distribution, we can determine the experimental upper limit on the rate of nuclear recoils in the accessible window of recoil energies $T_{\rm Xe}\in [T_1,T_2]$. In the limit of large DM masses, the rate per unit target mass is
\begin{equation}
    R_{\rm exp}= \frac{\kappa}{ m_{\rm Xe}} \,\frac{\sigma_{\rm DM, Xe}^{\rm lim}}{m_\DM}\,(\bar{v}\rho_{\rm DM})^{\rm local},
\end{equation}
where $\bar{v}$ denotes the mean DM velocity and $\kappa=\exp{[-2T_1/(\pi \,m_{\rm Xe}\bar{v}^2)]}-\exp{[-2T_2/(\pi \,m_{\rm Xe}\bar{v}^2)]}$ is a constant obtained from the integration of the Maxwellian distribution that describes the DM velocity distribution function in the SHM. 
Here, $\sigma_{\rm DM ,Xe}^{\rm lim}$ is the upper limit on the SI scattering cross section reported by the experiment which, assuming the full coherent enhancement, can be related to that with the protons, $\sigma_{\DM,p}^{\rm lim}$, as
\begin{equation}
    \sigma_{\rm DM ,Xe}^{\rm lim}=\sigma_{{\rm DM},p}^{\rm lim}A^2\bigg(\frac{\mu_{\rm Xe}}{\mu_p}\bigg)^2\, .
\end{equation}
In the limit of large DM masses, this gives:
\begin{equation}
    \sigma_{\rm DM, Xe}^{\rm lim}|_{m_\DM\gg m_{\rm Xe}} \simeq \sigma_{{\rm DM},p}^{\rm lim}A^2 \bigg(\frac{m_{\rm Xe}}{m_p}\bigg)^2.
\end{equation}
Thus, the experimental upper limit on the rate is given by
\begin{equation}
    R_{\exp}^{ u.l.}=\frac{\kappa}{ m_{\rm Xe}} \,(\bar{v}\rho_{\rm DM})^{\rm local} \,\frac{\sigma_{\DM,p}}{m_\DM}\bigg|_{m_\DM \gg m_{\rm Xe}} A^2 \bigg(\frac{m_{\rm Xe}}{m_p}\bigg)^2\, .
\end{equation}
The corresponding exclusion limit for our scenario is determined by implicitly solving $R_{\rm \exp}=R_{\rm th}$, where $R_{\rm th}$ is obtained from \cref{eq:totalrate} using the experiment energy range.

We consider the latest results by XENONnT~\cite{XENON:2025vwd}, which yield $\sigma_{\DM,p}^{\mathrm{lim}}/m_\DM=3.7\, \times 10^{-49}\ \rm  cm^2\ GeV^{-1}$. We also display projections for the future XLZD experiment, assuming an exposure of $200\,\rm ton\ yr$. Although no explicit value for the upper limit on the cross section in the large DM mass regime is provided, we obtain one by fitting the published projection~\cite{XLZD:2024nsu}, yielding $\sigma_{\DM,p}^{\mathrm{lim}}/m_\DM=2.9\, \times 10^{-51}\ \rm  cm^2\ GeV^{-1}$. For both experiments, we consider the recoil energy window $T_{\rm Xe}\in [3.3, 60.5]\ \rm keV$, corresponding to $\kappa=0.41$.

\paragraph{MiniBooNE}
For the MiniBooNE detector, we require the DM scattering rate, calculated using \cref{eq:totalrate} for proton targets and integrated over the experimental energy range, $T_p=[35\, \rm MeV,1.4\,\rm GeV]$, to remain below the upper limit on the counting rate $\Gamma_p$, $\Gamma_p<1.5 \times 10^{-32}\;\rm s^{-1}$ \cite{MiniBooNE:2020pnu}.
\paragraph{DUNE}
The projections for DUNE are obtained by imposing that the number of DM-induced events is smaller than the number of observed events $N_{\mathrm{obs}}$ at a significance $S=2$ with  $S=N_{\mathrm{obs}}/ \sqrt{N_{\mathrm{obs}}+N_{\mathrm{bkg}}}$, where the number of neutrino background events is computed as follows: \begin{equation}
    N_{\mathrm{bkg}}= N_{\rm Ar} t_{\exp} \sum_{\alpha} \int \frac{\sigma_{\nu_{\alpha}\rm Ar}}{A_{\rm Ar}}\frac{d^2 \Phi_{\nu_{\alpha}}}{dE_{\nu_{\alpha}}d\Omega}dE_{\nu_{\alpha}}d\Omega ,
\end{equation}
where $\alpha$ runs over electron and muon neutrinos (and antineutrinos), $A_{\rm Ar}$ is the argon mass number, and $N_{\rm Ar}$ is the number of nucleons. The differential atmospheric neutrino fluxes, ${d^2 \Phi_{\nu_{\alpha}}}/dE_{\nu_{\alpha}}d\Omega$ are computed using the HAKKM2014 model \cite{Honda:2015fha} and averaging the fluxes with the minimum and maximum solar modulation effect, while the neutral current neutrino-Ar cross sections  $\sigma_{\nu_{\alpha},\rm Ar}$ are computed using the event generator GENIE \cite{Andreopoulos:2009rq}. We consider a fiducial mass of 40 kton and an exposure of $t_{\exp}=10\,\mathrm{years}$ and a range of recoil energies between $[50\, \rm MeV,10\,\rm GeV]$ \cite{DUNE:2015lol}.

\bibliographystyle{JHEP}
\bibliography{biblio_extraCR}

\end{document}